# Chiral Zeeman effect enables field-selective orbital-polarized current in solids

Zhongqin Zhang[1,2], Cong Wang[1,2,3], and Wei Ji[1,2,3*]

[1] *AI-Driven Quantum Materials Research Center, School of Physics, Renmin University of China, Beijing 100872, China*

[2] *Key Laboratory of Quantum State Construction and Manipulation (Ministry of Education), Renmin University of China, Beijing 100872, China*

[3] *Xiongan Future Industrial Institute, Renmin University of China, Xiongan 071700, China*

*Email: wji@ruc.edu.cn (W. J.)

**Abstract:** Orbitronics seeks to harness the orbital angular momentum of electrons for information processing. Magnetic control of orbital polarization in solids is complicated by the fact that the orbital magnetic moment of a Bloch state need not be proportional to its local orbital angular momentum. Here, we predict a chiral Zeeman effect that restores the atom-like correspondence between energy-level splitting and local orbital chirality in solids. Through exchange and spin–orbit coupling, field-induced reorientation of magnetic moments generates an energy splitting between chiral eigenstates with opposite projections of local orbital angular momentum. The resulting splitting scales linearly with the out-of-plane magnetic moment. First-principles calculations support this mechanism across six materials with different magnetic orders and orbital characters. We predict a giant effective g factor of approximately 1,600 in monolayer $CrCl_3$ and strongly orbitally polarized charge currents in hole-doped MnTe. The orbital polarization can be switched by reversing the magnetic field while maintaining the direction of charge flow.

Keywords: Chiral Zeeman effect, orbital angular momentum, orbitally polarized current, spin–orbit coupling, gaint effective $g$ factor, orbitronics

Orbitronics seeks to generate, transport and manipulate electronic orbital angular momentum (OAM) as an information carrier, complementing the use of charge in electronics and spin in spintronics[1–3]. Orbital-polarized electric current, in which charge transport is accompanied by a finite net orbital-angular-momentum polarization of the carriers, provides a feasible way to generate and transport orbital-angular-momentum polarization in solids. Previous studies have explored various mechanisms for generating orbital-polarized electric currents and nonequilibrium orbital accumulation, including the orbital Hall effect[1,4] and the orbital Rashba–Edelstein effect[5]**.** In these electric-field-driven mechanisms, however, the direction of the orbital polarization is locked to that of the electric field and current, so that the orbital polarization direction cannot be switched independently of the electric current direction. An alternative mechanism is therefore required for independently generating and controlling orbital-polarization in charge currents.

Magnetic field can directly switch OAM by flipping the orbital magnetic moment (OMM) in single atoms where OAM and OMM are linearly coupled, known as the orbital Zeeman effect[6,7], which suggests itself as a potential route to such control in solids. The field induced switching of OMM extends to solids, where the OMM arises from the chirality of atom-like localized orbitals and the phase winding of Bloch states at $K$ and $K'$ in monolayer $WSe_2$[8,9] and $WSe_2/EuS$[10], Berry curvature at certain $k$ points in $TbV_6Sn_6$[11], and non-collinear spin texture induced chirality[12] in graphene/$Fe_3GeTe_2$. However, the OOM of a Bloch state in solids depends on the full wavefunction extending over multiple atoms and unit cells and need not be proportional to its local OAM[13]. Even a large Zeeman splitting therefore does not guarantee an orbitally polarized current. An alternative is to generate an effective Zeeman coupling directly to the local OAM. In optical lattice models, for example, rotating each lattice site about its own center lifts the degeneracy of the chiral $p_x \pm ip_y$ orbitals through an effective coupling $-L_z \cdot \Omega_z$, where $\Omega_z$ is the angular velocity of rotation[14]. In magnetic crystals, spin–orbit coupling (SOC) could provide an analogous mechanism through the $L_z \cdot S_z$ term. This suggests seeking magnets with an in-plane easy axis and a band-edge orbital doublet that retains opposite OAM projections despite electronic hybridization. A perpendicular magnetic field could then cants the spins out of plane, with its polarity selecting which orbital chirality dominates transport independently of the current direction.

Here, we predict a *chiral Zeeman effect* (CZE) in which spin-orbit coupling converts magnetic-field-induced out-of-plane tilting of magnetic moments into an energy splitting between states of opposite orbital chirality. Our model first shows that the splitting scales linearly with the out-of-plane component of the magnetic moment, yielding an effective Hamiltonian of the atomic orbital Zeeman form, $H = g_{eff}\mu_B l_z B_z$, in the linear-response regime of moment reorientation. Subsequent first-principles calculations identify the CZE in both *p*- and *d*-orbital doublets near the Fermi level in bulk MnTe and NiSe and van der Waals monolayers $MnSe_2$, $CrCl_3$, $CoBr_2$, and $CrO_2$. Given the estimated magnetic susceptibility using Monte Carlo simulations, the predicted effective *g* factor is over 1500 in monolayer $CrCl_3$. We next examined orbital polarized charge transport at proper doping levels. In hole-doped MnTe, we predict up to 89% orbital polarization of the charge current when the chemical potential lies between the split valence-band edges. Finally, we show that reversing the magnetic field switches the orbital polarization without reversing the current.

## General theorem

Consider a magnetic site whose moment lies in the $xy$ plane, say along *y*, in the absence of a field (Fig. 1a). A magnetic field along $z$ rotates the in-plane moment out of the *x*-*y* plane by an angle $\theta$, so that the moment direction $\hat{\boldsymbol{n}} = (0, \cos\theta, \sin\theta)$ (Fig. 1b). We further assume that this magnetic moment is exchange-coupled to electron spins at a site. At this site, we consider pair of local atomic orbitals whose linear combinations form two complex-conjugate eigenstates of $l_z$ with opposite nonzero eigenvalues (Fig. S1). For instance, $p_x$ and $p_y$ orbitals (Fig. 1c) can equivalently be represented in a chiral basis consisting of the equal-weight superpositions $p_{\pm} = (p_x \pm ip_y)/\sqrt{2}$ (Fig. 1d) which satisfy $l_z p_{\pm} = \pm p_{\pm}$. Including both exchange and spin–orbit couplings, a Hamiltonian reads

$$H = H_{EX} + H_{SOC} = -\frac{J}{2}\hat{\boldsymbol{n}} \cdot \boldsymbol{\sigma} + \frac{\lambda}{2}\boldsymbol{l} \cdot \boldsymbol{\sigma}, \tag{1}$$

where $J$ and $\lambda$ are the exchange and spin–orbit coupling constants, $\boldsymbol{\sigma} = (\sigma_x, \sigma_y, \sigma_z)$ is the vector of Pauli matrices acting on spin, $\boldsymbol{l} = (l_x, l_y, l_z)$ is the orbital angular momentum operator. Within the two-orbital subspace, all matrix elements of $l_x$ and $l_y$ vanish, so the SOC term reduces to $\boldsymbol{l} \cdot \boldsymbol{\sigma} = l_z \sigma_z$.

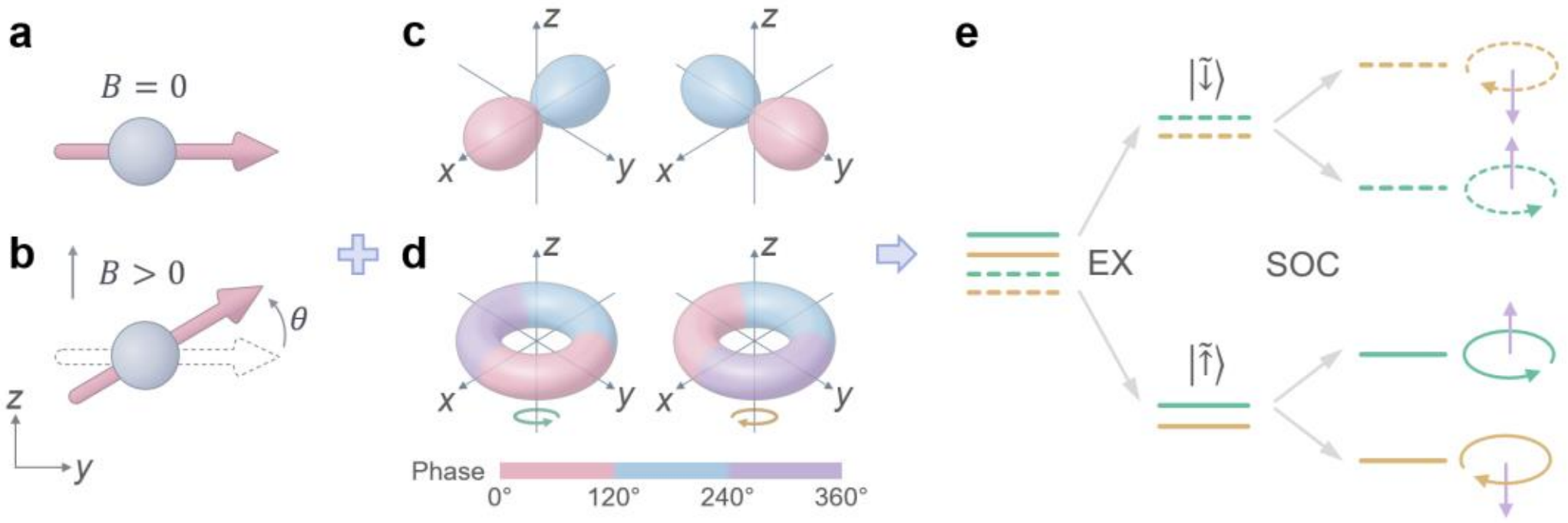

**Fig. 1: Schematic of the chiral Zeeman effect.** **a**,**b** Spin canting of the magnetic moment under an applied magnetic field. At $B = 0$ (**a**), the moment lies in the plane. At $B > 0$ (**b**), the moment tilts out of the plane by an angle $\theta$. **c,d** In the $\{|p_x\rangle, |p_y\rangle\}$ subspace (**c**), linear combinations of the two basis orbitals yield the two states with $m_l = +1 \text{ and } -1$ (**d**). The panel **d** show the phase winding of the resulting orbital wavefunctions (color scale: phase from 0° to 360°). **e**, Schematic of the orbital splitting in the chiral Zeeman effect. Exchange interaction (EX) splits the states by spin; SOC then further splits each spin branch into states of opposite chirality. Solid and dashed lines denote opposite spin states; green and brown denote states of opposite chirality.

We choose the spin quantization axis along the direction of the magnetic moment, $\hat{\boldsymbol{n}}$. As illustrated in Fig. 1e, the exchange interaction produces an energy splitting $J$ between the two spin eigenstates $|\tilde{\uparrow}\rangle$ and $|\tilde{\downarrow}\rangle$. When SOC is weak compared with the exchange splitting, we treat it as a perturbation and neglect the mixing between the two spin states. As detailed in Supplementary Note S1, projecting the Hamiltonian onto the spin-up subspace yields, up to a constant exchange-energy term, the effective Hamiltonian $H_{\tilde{\uparrow}} = \frac{\lambda}{2}\sin\theta \, l_z$ (with an opposite sign for the spin-down subspace). Let $m$ denote the fixed magnitude of the magnetic moment and $m_z = m\,sin\theta$ its out-of-plane component. In the linear-response regime, $m_z = \chi B$, where $\chi$ is the out-of-plane magnetic susceptibility per magnetic ion. The effective Hamiltonian in the spin-up subspace then takes the same form as the atomic orbital Zeeman Hamiltonian:

$$H_{\text{Chiral}} = \frac{\lambda}{2}\sin\theta\, l_z = \frac{\lambda}{2}\frac{m_z}{m}\, l_z = g_{eff}\mu_B B l_z, \tag{2}$$

where $\mu_B$ is the Bohr magneton and $g_{\text{eff}} = \frac{\lambda\chi}{2m\mu_B}$ is the effective $g$ factor. The effective $g$ factor is thus proportional to both the SOC strength $\lambda$ and the ratio $\chi/m$. It ranges from ~1 to ~$10^3$ across the materials studied here. For the $p_x$ and $p_y$ orbitals, eigenvalue–eigenstate pairs are $\left(\frac{\lambda}{2}sin\theta, p_+\right)$ and $\left(-\frac{\lambda}{2}sin\theta, p_-\right)$. The two eigenstates have equal and opposite on-site orbital angular momenta projections along $z$, $\langle l_z \rangle$, and thus form a chiral pair. Reorienting the magnetic moment out of the plane therefore lifts the degeneracy of the two orbital states. The resulting energy splitting $\Delta = \lambda sin\theta = \lambda\frac{m_z}{m}$ is directly proportional to the out-of-plane moment $m_z$—a key signature of the CZE.

This derivation identifies an orbital prerequisite and two characteristic signatures of the CZE: (i) Orbital composition: the relevant states derive predominantly from from a pair of local orbitals whose linear combinations have opposite orbital chirality. (ii) Band splitting: the SOC-induced splitting $\Delta$ is directly proportional to the out-of-plane magnetic moment $m_z$. (iii) Chiral eigenstates: the two split eigenstates have equal and opposite $\langle l_z \rangle$. Moreover, in the CZE, the magnetic field splits the orbital states by reorienting the magnetic moments, rather than by coupling directly to the orbital magnetic moment, as in the conventional orbital Zeeman effect in solids.

## Material realization

Through first-principles calculations, we identify several candidate materials that can host the CZE, including MnTe (Fig. 2), NiSe (Fig. S6), $MnSe_2$ (Fig. S7), $CoBr_2$ (Fig. S8), $CrCl_3$ (Fig. S9), $CrO_2$ (Fig. S10). We first consider MnTe as a representative example. As shown in Fig. 2a, MnTe consists of alternating layers of Mn and Te stacked along the $c$ axis. The Mn moments align ferromagnetically within each layer and antiferromagnetically between adjacent Mn layers. Its nonrelativistic spin point group is $^{2}6/^{2}m^{2}m^{1}m$, and the $C_6t_{1/2}$ operation along the $c$ axis relates the two spin sublattices, making MnTe an altermagnet[18,19], whose bands exhibit spin splitting along the L–Γ–L' path (Fig. 2b, c). MnTe is a *p*-type semiconductor[12]. In the absence of SOC, the valence-band maximum (VBM) of MnTe lies at the A point and derive predominantly from Te $p_x$ and $p_y$ orbitals (Fig. 2d, e). The Néel vector of MnTe lies along the $y$ direction[13]. Although the magnetic moments reside primarily on Mn sites, they are exchange-coupled to the spins of the Te-derived VBM states through hybridization between Mn 3*d* and Te 5*p* orbitals. The resulting effective Hamiltonian at A maps onto the general model introduced above, as detailed in Supplementary Note S2.

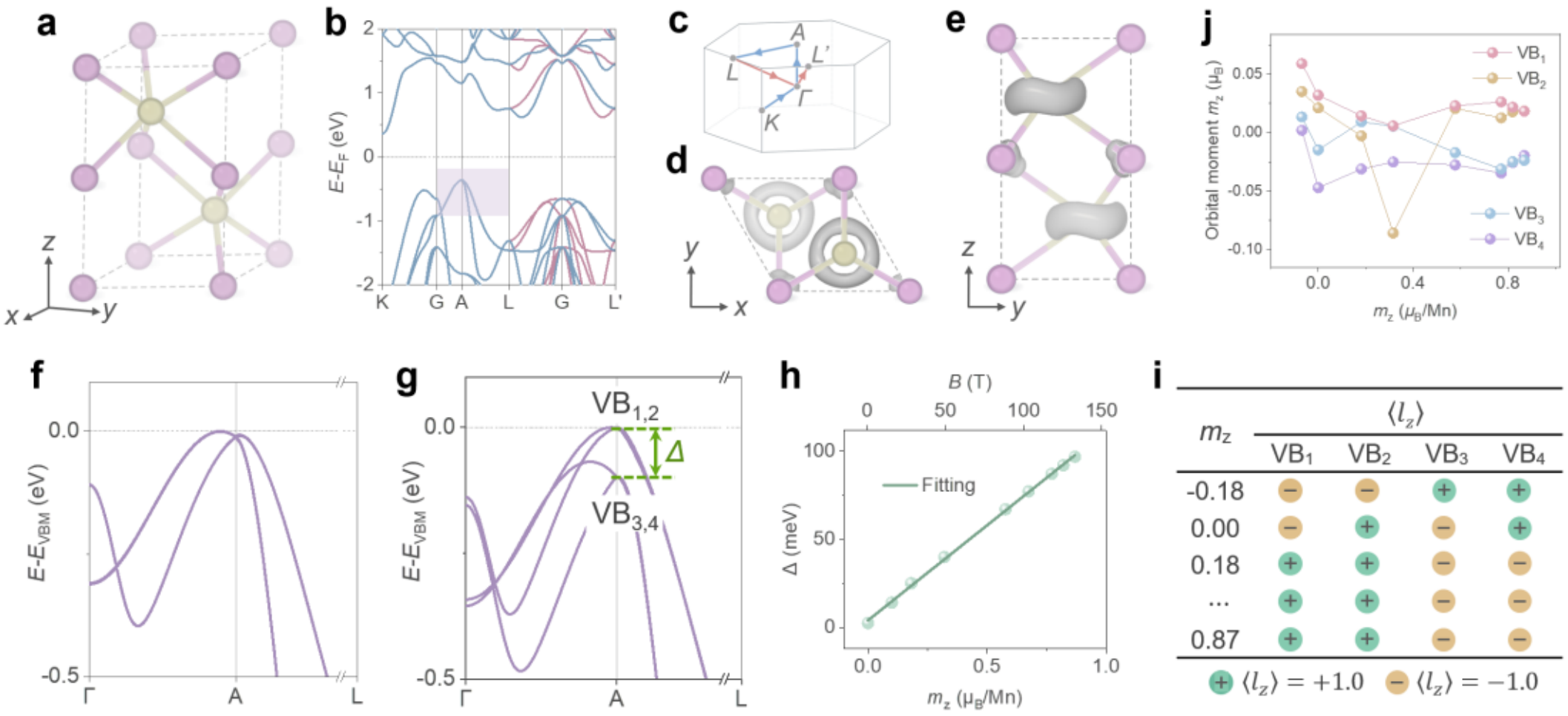

| $m_z$ | $\langle l_z \rangle$ | | | |
| --- | --- | --- | --- | --- |
| | $VB_1$ | $VB_2$ | $VB_3$ | $VB_4$ |
| -0.18 | − | − | + | + |
| 0.00 | − | + | − | + |
| 0.18 | + | + | − | − |
| ... | + | + | − | − |
| 0.87 | + | + | − | − |

⊕ $\langle l_z \rangle = +1.0$ ⊖ $\langle l_z \rangle = -1.0$

**Fig. 2: Chiral Zeeman effect in MnTe. a**, Crystal structure of MnTe. Purple and brown spheres represent Mn and Te atoms. **b**, Band structure of MnTe without SOC. Red and blue lines denote opposite spin channels. **c**, Brillouin zone of MnTe with the band-structure path indicated. **d,e**, Top and side views of the wavefunction norm at the A-point VBM in MnTe (isolevel 0.0418 e $Å^{-3}$) . **f,g**, Band structures with SOC near the A point (purple box in **b**) at $m_z = 0$ (**f**) and $m_z = 0.87\ \mu_B$ (**g**). The four valence bands split into $VB_{1,2}$ (upper pair) and $VB_{3,4}$ (lower pair), with splitting $\Delta$ indicated. **h**, Splitting $\Delta$ as a function of the out-of-plane magnetic moments $m_z$. The dark green line shows linear fitting. **i**, Table of local orbital angular momentum $\langle l_z \rangle$ for the four valence bands ($VB_1$–$VB_4$) at different values of $m_z$. **j**, $z$ components of orbital magnetic moments of bands $VB_1$–$VB_4$ at the A point.

To test this prediction, we performed first-principles calculations including SOC for a series of magnetic configurations in which the Mn moments on the two sublattices tilt symmetrically in the $y$–$z$ plane from the $\pm y$ towards $+z$. When the moments lie along the $\pm y$ direction ($m_z = 0$), the fourfold-degenerate valence states at the A point splits into two doubly degenerate levels separated by $\Delta_{C3} = 2.4\ meV$ (Fig. 2f). This splitting arises from the breaking of the threefold rotational symmetry $C_3$ about the $c$ axis by the in-plane magnetic moments in the presence of SOC[20]. As shown in ref. 20, this small splitting arises at second order in SOC and is therefore beyond the first-order treatment in Eq. (2). Upon introducing spin canting ($m_z \neq 0$), the energy separation between the two groups of valence bands at the A point, $VB_{1,2}$ and $VB_{3,4}$, increases markedly (Fig. S4, Fig. 2g). As the canting angle continues to increase, $m_z$ grows, and the splitting $\Delta$ at the A point increases accordingly (Fig. S4, Fig. 2h). This splitting vanishes in the absence of SOC, even when spin canting is present (Fig. S5). Importantly, $\Delta$ increases approximately linearly with $m_z$, with a slope of 107 meV/$\mu_B$. For a Te 5p SOC constant of $\lambda$ = 540 meV[21] and a Mn magnetic moment $m = 5\mu_B$, Eq. (2) predicts a slope of $\lambda/m$ = 108 meV/$\mu_B$, in excellent agreement with the first-principles result.

We further calculated the expectation value of the $z$ component of the local orbital angular momentum, $\langle l_z \rangle$, for each of the four valence bands at the A point (Fig. 2i). At $m_z = 0$, in the calculated eigenbasis, both the upper ($VB_1$, $VB_2$) and lower ($VB_3$, $VB_4$) doublets contain states of opposite orbital chirality, with $\langle l_z \rangle = +1.0$ and $-1.0$. For $m_z > 0$, by contrast, the two orbital chiralities become energetically separated. $VB_1$ and $VB_2$ both have $\langle l_z \rangle = +1.0$, whereas $VB_3$ and $VB_4$ both have $\langle l_z \rangle = -1.0$, corresponding to the nearly pure $p_+$ and $p_-$ orbital chracter, respectively. Reversing the sign of $m_z$ reverses the orbital polarization. These results are consistent with the model prediction (Eq. 2).

Thus, our first-principles calculations support the chiral Zeeman effect in MnTe in three respects: (i) the states relevant derive predominantly from Te $5p_x$ and $5p_y$ orbitals; (ii) the SOC-induced splitting grows approximately linearly with $m_z$, and the slope quantitatively agrees with $\lambda/m$; (iii) the two groups of split band have opposite signs of $\langle l_z \rangle$. These are fully consistent with the criteria established in the *General theorem* section. Moreover, in MnTe, the *z* components of the orbital magnetic moments of all four valence bands at A are smaller than 0.1 $\mu_{\mathrm{B}}$ in magnitude (Fig. 2j). The pronounced band splitting despite these small out-of-plane orbital magnetic moments further illustrates the distinction between the CZE and the conventional orbital Zeeman effect discussed above.

Beyond MnTe, we also identified the CZE in NiSe (Fig. S6), $MnSe_2$ (Fig. S7), $CoBr_2$ (Fig. S8), $CrCl_3$ (Fig. S9) and $CrO_2$ (Fig. S10) using DFT. We focus on monolayer $CrCl_3$ and $CrO_2$, two van der Waals ferromagnets in which the CZE involves ligand *p* and transition-metal *d* orbitals, respectively. Monolayer $CrCl_3$ (Fig.3a) is ferromagnetic semiconductor. In the absence of SOC, the two highest valence bands at Γ are degenerate (purple box in Fig. 3b) and derive predominantly from Cl $p_x$ and $p_y$ orbitals (Fig. S8 a). With SOC included and the Cr moments lying in the plane, these states remain nearly degenerate (Fig. 3c). As the Cr moments rotate out of the plane, the energy separation $\Delta$ between the two states increases approximately linearly with $m_z$ (Fig. 3d,i; Fig. S8e). The two split states carry opposite orbital chirality (Fig. S8f), consistent with the CZE. $CrO_2$ (Fig. 3e) is a ferromagnetic metal. Unlike the cases above, here CZE involves predominantl Cr $d_{xz}$ and $d_{yz}$ orbitals (Fig. S9 d,e) rather than on $p$ orbitals. As shown in Fig. 3f–h, the splitting in $CrO_2$ occurs at two highest occupied bands at the M point. Despite their distinct orbital characters, $CrCl_3$ and $CrO_2$ exhibit nearly identical slopes of $\Delta$ versus $m_z$ (Fig. 3i). More generally, across all six materials studied here, the slopes obtained from DFT agree well with the corresponding values of $\lambda/m$ predicted by Eq. (2) (Fig. 3j). This quantitative agreement across materials with different dimensionalities, magnetic orders and orbital characters supports the generality of the chiral Zeeman effect in solids.

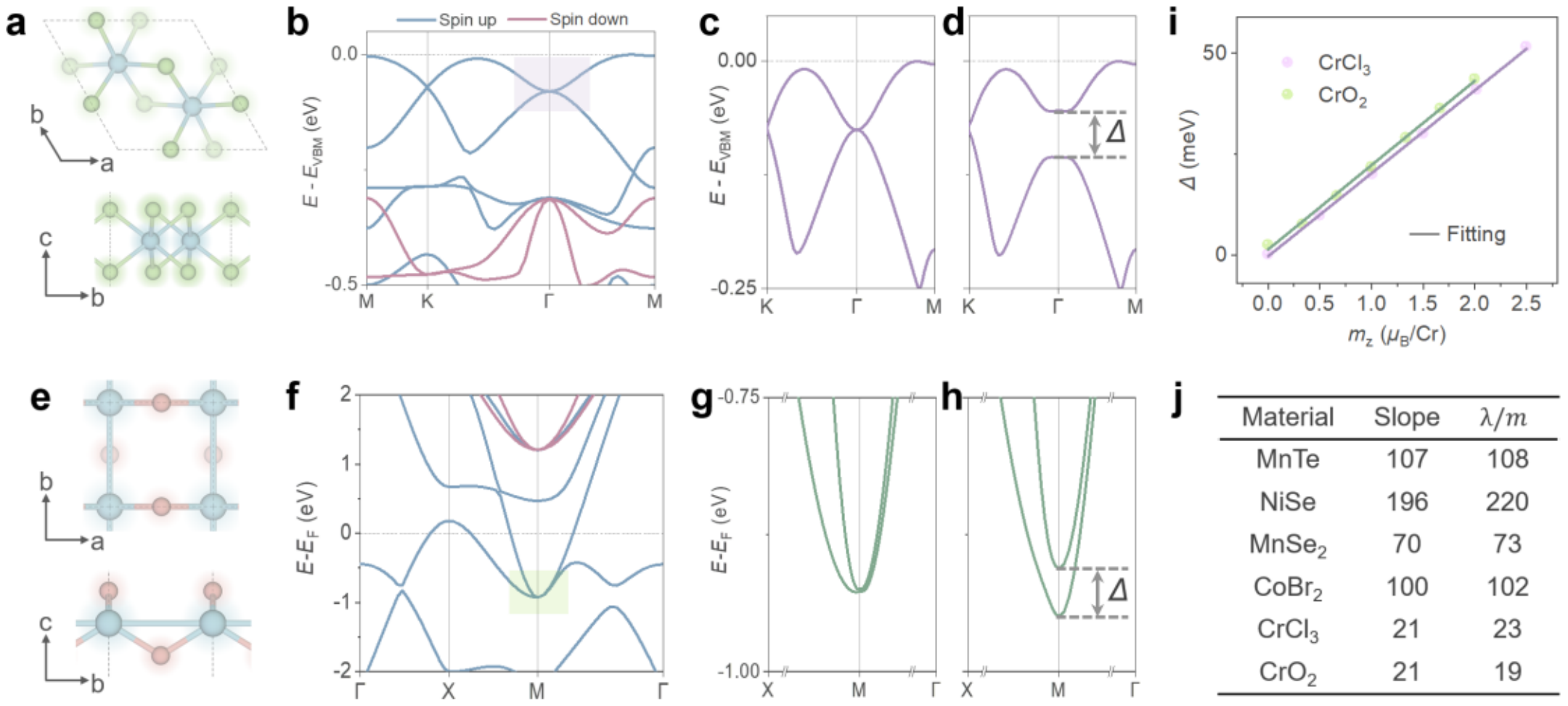

| Material | Slope | $\lambda/m$ |
| --- | --- | --- |
| MnTe | 107 | 108 |
| NiSe | 196 | 220 |
| $MnSe_2$ | 70 | 73 |
| $CoBr_2$ | 100 | 102 |
| $CrCl_3$ | 21 | 23 |
| $CrO_2$ | 21 | 19 |

**Fig. 3: Chiral Zeeman effect in $CrCl_3$ and $CrO_2$**. **a**, Top and side views of the crystal structure of $CrCl_3$. Blue and green spheres represent Cr and Cl atoms. **b**, Band structure without SOC. Blue and red lines denote spin-up and spin-down bands; the purple box marks the *k*-region where the chiral Zeeman effect occurs. **c,d**, Band structures including SOC for $m_z = 0$ (**b**) and $2.5\,\mu_B$ (**c**), respectively. $\Delta$ denotes the band splitting. **e–h**, Same as **a–d**, but for $CrO_2$. Blue and red spheres represent Cr and O atoms. **i**, Band splitting $\Delta$ as a function of $m_z$ for $CrCl_3$ and $CrO_2$; solid lines show linear fits. **j**, Comparison of DFT-calculated slopes of $\Delta$ versus $m_z$ with the expected slope $\lambda/m$ from Eq. (2) for five materials: MnTe, NiSe, $MnSe_2$, $CoBr_2$, $CrCl_3$ and $CrO_2$,. The SOC parameters $\lambda$ for Te, Se, Cl, Cr and Br were taken from Refs 21, 22, 23,24 and 25.

## Giant effective $g$ factor and orbital-polarized current

The two characteristic features of the CZE—energy splitting and chiral eigenstates—give rise to experimentally measurable signatures. The field-induced band splitting, which scales linearly with $m_z$, could be probed by magneto-angle-resolved photoemission spectroscopy or scanning tunnelling spectroscopy. The opposite orbital chiralities of the split states could be resolved by circular-dichroism angle-resolved photoemission spectroscopy. Together, these two features can also give rise to charge-transport phenomena, orbital-polarized charge currents being one example. In the following, we discuss two experimentally observable consequences of these two features: the giant effective $g$ factor associated with the band splitting, and orbital-polarized charge transport arising from their combined effect.

For a Zeeman-type band splitting, $\Delta \sim g_{eff}\mu_B B$, and thus the effective $g$ factor, $g_{eff}$, characterizes the sensitivity of the band splitting to an applied magnetic field. In the chiral Zeeman effect, in the linear-response region $m_z = \chi B$, $g_{eff} = \frac{\lambda\chi}{2m\mu_B}$ is determined primarily by the elemental spin–orbit coupling strength $\lambda$ and the magnetic susceptibility $\chi$ of the material. Specifically, $\lambda/m$ can be estimated from the atomic SOC constants of the orbital-bearing elements together with the magnetic moment magnitude, or inferred from the slope of $\Delta$ versus $m_z$ in first-principles calculations. The out-of-plane magnetic susceptibility $\chi$ can be obtained from experimental measurements or Monte Carlo simulations. Combining our DFT calculations with Monte Carlo simulations at 2 K (Supplementary Fig. S11), in MnTe, although Te has a large SOC strength (~540meV), its susceptibility is small ($\chi \sim 6.6 \times 10^{-3}\ \mu_B/T$, consistent with experiment[26]), resulting in $g_{eff} = 6.1$. In contrast, monolayer $CrCl_3$ has a larger susceptibility ($\chi \sim 8.8\ \mu_B/T$) leading to $g_{eff}$ as high as 1596.3, significantly exceeding previously reported giant orbital $g$-factors[12,27,28]. These results highlight that a large magnetic susceptibility can compensate for relatively weak SOC, providing a route to giant effective $g$ factors. Moreover, although $\chi$ and hence $g_{eff}$ are approximately constant in the two examples discussed above, the relationship between the magnetic moment and the magnetic field may gradually deviate from linearity, causing the effective susceptibility and the corresponding $g_{eff}$ to vary with the magnetic field. Thus, the chiral Zeeman effect not only provides a band-splitting mechanism distinct from the conventional orbital Zeeman effect, but also offers a route to realize giant effective $g$ factors tunable by magnetic field.

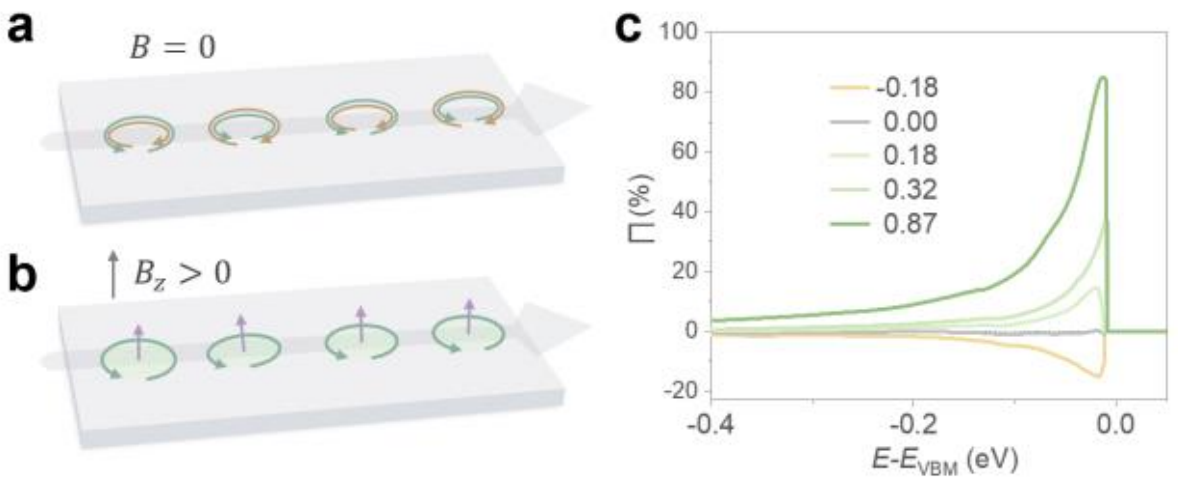

**Fig. 4: Orbital-polarized transport induced by the chiral Zeeman effect in MnTe.** **a,b**, Schematic illustration of orbital polarization of charge carriers in a crystal. At $B = 0$ (**a**), the orbitally unpolarized current is illustrated by carriers with vanishing local OAM. At $B_z > 0$ (**b**), spin canting lifts this degeneracy, and the carriers acquire a net orbital angular momentum. Purple arrows indicate local orbital angular momentum; green and brown loops denote states of opposite chirality; the gray arrow indicates the direction of charge transport. **c**, Orbital polarization $\Pi$ as a function of energy relative to VBM at different values of $m_z$ in MnTe.

In addition to charge and spin, charge carriers can also carry orbital angular momentum. However, orbital quenching or cancellation between the transport contributions of states with opposite OAM can suppress the net orbital polarization of a charge current (Fig. 4a). In semiconductors where the CZE occurs near a band edge, such as MnTe and $CoBr_2$, doping can position the Fermi level between the split band edges. Under these conditions, states of one orbital chirality can dominate charge transport, giving rise to an orbitally polarized current (Fig. 4b). Taking MnTe as an example, we calculated the orbital polarization $\Pi$ as a function of the Fermi level for different values of the out-of-plane moment $m_z$. $\Pi$ is normalized ratio of the longitudinal orbital current to the charge current, as defined in Supplementary Note S5. As illustrated in Fig. 4c, its magnitude varies with the magnitude of $m_z$ and with the position of the Fermi level, while its sign tracks that of $m_z$. At $m_z = 0.87\,\mu_B$, $\Pi$ reaches a maximum of 89.3%, indicating a strongly orbitally polarized transport current. The maximum lies 12 meV below the VBM, where the hole concentration is approximately $1.4 \times 10^{18}$ $cm^{-3}$, within the range accessible by doping. Upon field reversal, the chiral levels invert, reversing the direction of the orbital polarization of the charge carriers, as shown in the light brown line in Fig. 4c. In a ferromagnetic semiconductor with remanent out-of-plane magnetization and the CZE near a band edge, orbital polarization of the charge current could persist in the absence of an applied magnetic field. Such materials, however, remain to be identified. Thus, the chiral Zeeman effect offers a route to orbital-polarized charge currents whose polarization can be controlled in both magnitude and direction by the magnetic field.

In summary, we have theoretically identified a chiral Zeeman effect that restores the atom-like correspondence between energy-level splitting and local orbital chirality in solids. Our model reveals that the interplay of exchange and spin–orbit coupling gives rise to an energy splitting proportional to the out-of-plane magnetic moment, in quantitative agreement with first-principles calculations for six magnetic materials. In MnTe, hybridization between Mn 3d and Te 5p orbitals enables the orientation of the Mn moments to determine the relative energies of Te $p_+$ and $p_-$ states. Consequently, reversing the magnetic field can switch the orbital polarization of a charge current without reversing the current itself. Furthermore, the giant effective g factor predicted for monolayer $CrCl_3$ illustrates how a large magnetic susceptibility can compensate for relatively weak spin–orbit coupling. Our findings suggest that magnetic semiconductors with a large out-of-plane susceptibility and band-edge states of opposite orbital chirality are promising candidates for generating and magnetically controlling orbitally polarized currents.

**Acknowledgements**

We gratefully acknowledge the financial support from the Ministry of Science and Technology (MOST) of China (Grant No. 2023YFA1406500), the National Natural Science Foundation of China (Grants No. 52461160327, No. 92477205 and No. 12674248). C.W. discloses support for the research of this work from the Young Elite Scientists Sponsorship Program of the Beijing High Innovation Plan (No. 20250666) and the Fundamental Research Funds for the Central Universities, and the Research Funds of Renmin University of China (No. 24XNKJ17). Calculations were performed at the Physics Lab of High-Performance Computing (PLHPC) and the Public Computing Cloud (PCC) of Renmin University of China. Z.Z. is supported by the Outstanding Innovative Talents Cultivation Funded Programs 2026 of Renmin University of China.